\documentclass[draft]{agujournal2019}
\usepackage{blkarray}
\usepackage{url} 
\usepackage{lineno}
\usepackage[inline]{trackchanges} 
\usepackage{soul}
\usepackage{amsmath}
\usepackage{graphicx}
\usepackage{subcaption}
\usepackage{color}
\nolinenumbers
\draftfalse

\journalname{arXiv: Ocean Sciences and Data Analysis}

\begin{document}

%
%


\title{Four-dimensional North Pacific variability and regional impacts from a high-resolution ocean reanalysis}

%
%




\authors{Danielle Lafarga\affil{1,2}, Michael G. Jacox \affil{3}, and Michael A. Alexander \affil{4}, \\Samuel S.P. Shen \affil{5}}

 \affiliation{1}{Computational Science Research Center, San Diego State University, San Diego, California, USA}
 \affiliation{2}{NOAA EPP Center for Earth System Sciences and Remote Sensing Technologies, San Diego State University, San Diego, California, USA}
 \affiliation{3}{Ecosystem Science Division, NOAA Southwest Fisheries Science Center, Monterey, California, USA}
 \affiliation{4}{Department of Atmospheric and Oceanic Sciences, University of Colorado Boulder, Boulder, Colorado, USA}
 \affiliation{5}{Department of Mathematics and Statistics, San Diego State University, San Diego, California, USA}



\correspondingauthor{Danielle Lafarga, \texttt{dlafarga9505@sdsu.edu}; Samuel Shen}{sshen@sdsu.edu}



\begin{keypoints}
\item 3D empirical orthogonal functions are analyzed for North Pacific ocean temperature variability using a high-resolution reanalysis.
\item Leading 3D EOFs and rotated EOFs are qualitatively consistent with prior 2D studies but offer additional information.
\item Eastern and Central Pacific El Ni\~nos have distinct depth signatures along the North American west coast.
\end{keypoints}

%
%

%
%


\begin{abstract}
Interannual variability in the tropical and North Pacific, particularly the El Ni\~no–Southern Oscillation (ENSO), has been extensively studied. However, leading patterns of variability are typically explored based on surface conditions, omitting subsurface variability that is physically and ecologically important. Here, we use 3-dimensional empirical orthogonal functions (3D EOFs) to explore upper ocean ($\sim$500 meters) temperature variability in the North Pacific in a high-resolution (1/12$^\circ$) global ocean physics reanalysis for the period 1994 - 2021. The two leading 3D EOF modes represent 46\% cumulative variance with the first 3D EOF showing ENSO, and the second showing the Pacific meridional mode. We apply a 45$^\circ$ rotation to the first two 3D EOFs and create the E and C indices, associated with Eastern Pacific (EP) and Central Pacific (CP) El Ni\~no events, respectively. The E pattern shows eastern tropical Pacific warming confined to a smaller region than the canonical ENSO; the C pattern displays both central Pacific near-surface warming and strong warming in the thermocline east of the dateline. We also show distinct signatures of CP and EP El Ni\~no in the California Current System along the North American west coast; EP-related anomalies are concentrated in the thermocline in a narrow coastal band, while CP-related anomalies are more widespread but are predominantly in the near surface (upper $\sim$50 meters). This high-resolution 3D analysis sets the stage for a more detailed and nuanced understanding of ENSO’s regional influences, especially in coastal regions.
\end{abstract}

\section*{Plain Language Summary}
El Ni\~no-Southern Oscillation (ENSO) is one of the most important climate patterns, causing significant ocean temperature anomalies that affect weather, marine life, and economies worldwide. Scientists have extensively studied how the Pacific Ocean surface changes during ENSO, but less attention has been paid to important temperature changes beneath the surface. This study analyzes temperature anomalies in the upper 500 meters of the Pacific Ocean from 1994 - 2021 to examine ENSO and the Pacific meridional mode. These climate patterns are then combined to distinguish the two types of El Ni\~no events: Eastern Pacific El Ni\~no and Central Pacific El Ni\~no. We find that Eastern Pacific El Ni\~no causes warming in a concentrated area of the eastern tropical Pacific and affects deep waters along a narrow strip of the North American west coast. Central Pacific El Ni\~no causes warming in the central Pacific and affects a wide area of shallow waters (upper 50 meters) along the North American west coast. By analyzing how temperature anomalies vary in latitude, longitude, depth, and time simultaneously, our research provides a foundation for a more detailed understanding of ENSO and its regional impacts.

%
%

%


%
%
%
%
\section{Introduction}
The Pacific contains several large-scale phenomena that contribute to ocean temperature variability. El Ni\~no-Southern Oscillation (ENSO) \cite{Weare_1976}, with individual events often categorized as Eastern Pacific (EP) or Central Pacific (CP) \cite{Ashok2007, kao2009, Kug_Jin_An_2009}, and the North Pacific meridional mode (NPMM) \cite{Chiang_Vimont_2004} are widely studied leading modes of climate variability in this region. While sea surface temperature anomalies (SSTA) are commonly used to define these modes, subsurface ocean temperature anomalies (SOTA) associated with the leading patterns of climate variability can provide additional insight into their distinguishing characteristics and regional expressions.   

Multi-layer ocean analyses have advanced our understanding of phenomena through their exploration of subsurface structure. Previous studies have used SOTA to identify distinguishing features and mechanisms for EP and CP El Ni\~no types \cite{Ashok2007, xu2012, kao2009}, define a subsurface index to help classify and separate them \cite{Yu2009}, and link the trade wind charging mechanism related to the NPMM as a precursor to mature El Ni\~no \cite{Anderson_Perez_2015}. \citeA{Ashok2007}, \citeA{kao2009}, \citeA{Yu2009}, and \citeA{Anderson_Perez_2015} analyzed subsurface patterns using principal component analysis (PCA) of SSTA and lagged correlations to SOTA. In contrast, \citeA{xu2012} computed subsurface variability using PCA on a zonal average between 5$^\circ$S - 5$^\circ$N. These studies emphasized the importance of multi-layer dynamics, but limited their PCA to either the surface or a zonal cross-section. To fully resolve the spatiotemporal structure of ocean variability in the North Pacific, we compute 3-dimensional empirical orthogonal functions (3D EOFs) on the high-resolution (1/12$^\circ$) global ocean physics reanalysis (GLORYS) ocean temperature data. We explore the subsurface patterns for ENSO, its EP and CP expressions, and the NPMM, focusing on the tropical and North Pacific in the upper $\sim$500 meters. Our use of high-resolution data allows for detailed analysis of regional effects from both El Ni\~no types, specifically along the U.S. West Coast (USWC), within the California Current System (CCS). 

The remainder of this paper is organized as follows: Section \ref{data and methods} describes the GLORYS reanalysis, data processing methods, and the approach used to isolate different ENSO types. Section \ref{results} presents the results from the 3D EOF calculation and the rotated indices. Section \ref{Conclusions} offers discussion and conclusions from the analysis. 

\section{Data and Methods}\label{data and methods}
The ocean temperature in this study is from the global ocean physics reanalysis (GLORYS) \cite{GLORYS}, a high-resolution  ($1/12^{\circ}$ by $1/12^{\circ}$) data assimilative global ocean simulation available from the Copernicus Marine Environment Monitoring Service. We use latitude ($20^{\circ}$S - $70^{\circ}$N) and longitude ($120^{\circ}$E - 60$^{\circ}$W) ranges similar to \citeA{Weare_1976} for the North Pacific to capture ENSO and the NPMM variability. Although these modes are primarily tropical phenomena, we include the full North Pacific in our domain to explore their influence on the extratropics \cite{Alexanderetal2002, Capotondi_2019}. The GLORYS data contains 50 depth layers; we use only the upper 32 (surface - 541.09 meters), which are sufficient to represent the variability of the aforementioned modes. Focusing on the timing of ENSO events, which peak in boreal winter, we use December-January-February (DJF) means of GLORYS ocean temperature data from 1993-94 to 2020-21. 

The 3D EOFs are calculated from temporal covariance following the methods in \citeA{EOF_high_res_1967}. Using temporal covariance is preferable because it requires much less computer memory than spatial covariance methods, which can be prohibitively expensive for high-resolution 3D data. The covariance is calculated from a volume-weighted anomaly matrix constructed following \citeA{Lafarga-2023} for a 3D analysis. To further consider computational memory cost, the matrix multiplication required for calculating temporal covariance and 3D EOFs are performed using a partitioned approach. For temporal covariance, partitioned segments of the transposed anomaly matrix are sequentially read in and multiplied by corresponding partitioned segments of the anomaly matrix until the full multiplication is complete. Similarly, 3D EOFs are calculated by multiplying partitioned segments of the anomaly matrix with the eigenvectors of the temporal covariance matrix.

Herein, we focus on the first two principal components (PCs) and EOFs, which are associated with ENSO and the NPMM, respectively. Following \citeA{Takahashi2011}, we apply a 45$^\circ$ rotation to our first two EOFs and PCs and create two new indices characterizing Central Pacific (CP) and Eastern Pacific (EP) El Ni\~no (see Eq. \ref{Eq: C and E index}).
\begin{align}\label{Eq: C and E index}
    C &= (PC1 + PC2)/\sqrt{2}\\ \nonumber
    E &= (PC1 - PC2)/\sqrt{2}
\end{align}
For the interpretation of each feature, we focus on the positive spatial pattern expressions of the modes (i.e., ENSO, NPMM, CP, and EP El Ni\~no) in our results.

To contextualize our results, we compare them against several established indices. The ENSO indices are calculated as area-averaged SSTA from GLORYS: Ni\~no 1+2 (10$^\circ$S - 0, 90$^\circ$ - 80$^\circ$W), Ni\~no 3 (5$^\circ$S - 5$^\circ$N, 150$^\circ$ - 90$^\circ$W), and Ni\~no 4 (5$^\circ$S - 5$^\circ$N, 160$^\circ$E - 150$^\circ$W). 

Similarly, the El Ni\~no Modoki Index (EMI) \cite{Ashok2007} is calculated as an area-average of multiple Pacific regions designed to capture the cold-warm-cold pattern characteristic of CP El Ni\~no. The three areas are: A (10$^\circ$S - 10$^\circ$N, 165$^\circ$E - 140$^\circ$W), B (15$^\circ$S - 5$^\circ$N, 110$^\circ$ - 70$^\circ$W), and D (10$^\circ$S - 20$^\circ$N, 125$^\circ$ - 145$^\circ$E). 

We also calculate the NPMM index using a modified approach that requires only temperature data \cite{Amaya_2019, NCAR_Amaya}. This calculation involves three steps: (i) remove the linear trend from anomalies, (ii) remove ENSO influence by linearly regressing out the first EOF of tropical Pacific SSTA (20$^{\circ}$S - 20$^{\circ}$N, 140$^{\circ}$E - 90$^{\circ}$W), and (iii) compute EOFs and PCs from regional SSTA fields (20$^{\circ}$S - 30$^{\circ}$N, 175$^{\circ}$E - 95$^{\circ}$W). 


\section{Results}\label{results}
\subsection{Leading patterns of variability}
The first two 3D EOFs, representing a 46\% cumulative variance, characterize ENSO and the NPMM. Their spatial patterns reproduce the expected surface expressions based on previous 2D studies that define the rotated indices \cite{Takahashi2011,Vimont2014}, while also including the subsurface signature of each pattern.
 
\begin{figure}[h!]
    \centering
    \includegraphics[width=0.8\linewidth]{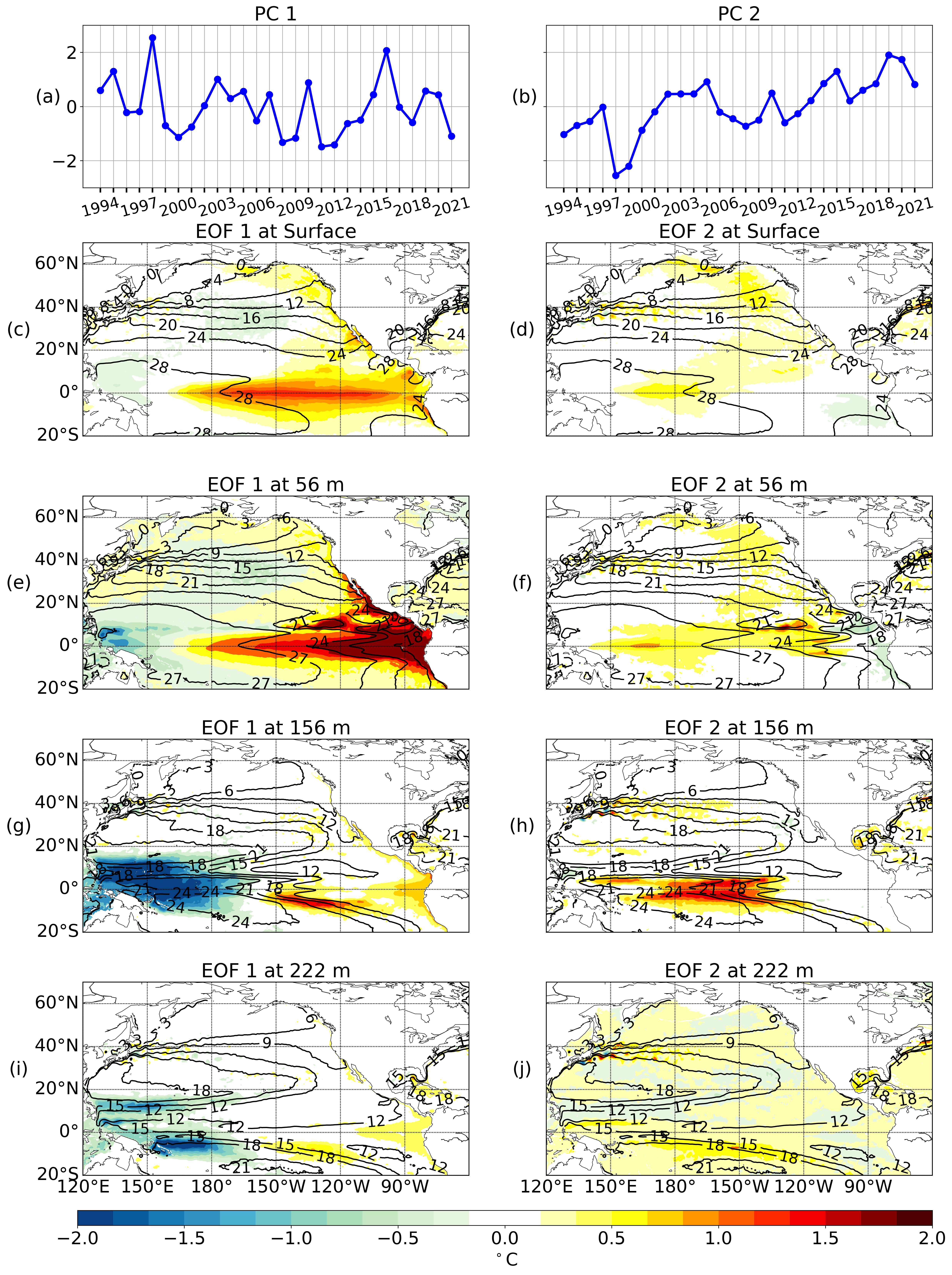}
    \caption{Visualization of the first two EOFs and their PCs: 3D EOF 1 and PC 1 (left column) and 3D EOF 2 and PC 2 (right column) for the North Pacific Ocean. EOFs are displayed at four depth layers (surface, 56 meters, 156 meters, 222 meters). These depths were chosen for EOF 1 to show ENSO, and EOF 2 to show the NPMM. The depth values are in accordance with depth layers defined by GLORYS.}
    \label{fig:01}
\end{figure}

The first EOF (37\% variance) has a surface ENSO signal in its positive phase with equatorial warming extending from the South American coast to the date line (Fig. \ref{fig:01}(c)). Consistent with this spatial pattern, the corresponding time series (PC 1) shows strong correlations with the Ni\~no 1+2 (0.813), Ni\~no 3 (0.924), and Ni\~no 4 (0.873) indices. The PC 1 maxima at 1998 and 2016 reflect strong El Ni\~no events, while its minima correspond to La Ni\~na years in 1999, 2000, 2008, and 2011.


\begin{figure}[h!]
    \centering
    \includegraphics[width=0.95\linewidth]{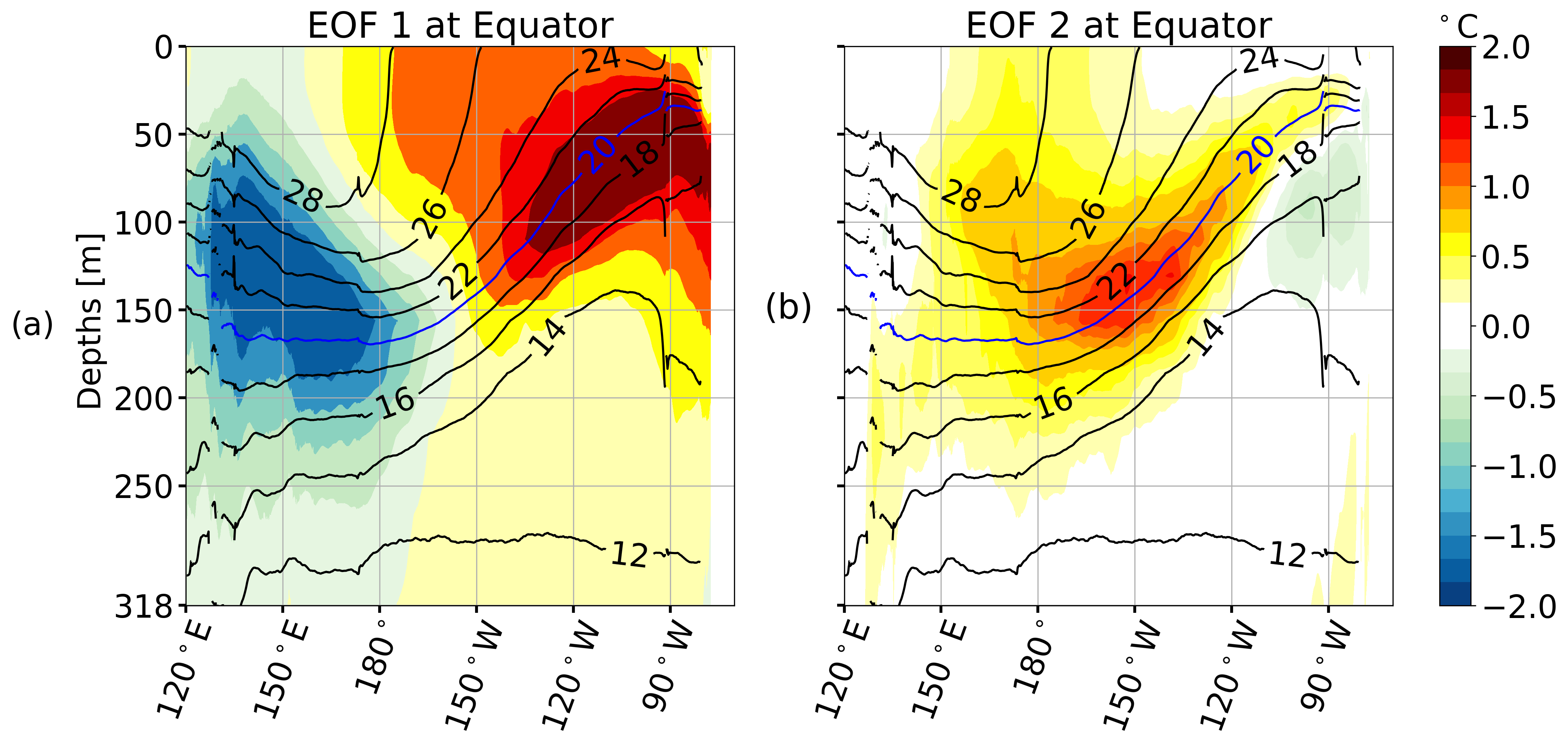}
    \caption{Depth-zonal view of the first two EOFs over the tropical region. The values displayed in color are taken as the average of 3D EOFs from 5$^{\circ}$S to 5$^{\circ}$N. Both panels are from surface to 318 meters; the weak variability after 318 is not shown. Black contours are isotherms from boreal winter (DJF) climatology. The blue contour is the 20$^{\circ}$C isotherm to represent the thermocline.}
    \label{fig:02}
\end{figure}

The subsurface temperatures of EOF 1 contain the canonical dipole pattern of ENSO with a cool western tropical Pacific and warm eastern tropical Pacific, evident in a zonal cross-section averaged from 5$^\circ$S to 5$^\circ$N (Fig. \ref{fig:02}(a)). In the upper 70 meters, the eastern Pacific warming extends past the date line with maximum intensity between 145$^\circ$ - 80$^\circ$W along the thermocline (25 - 120 meters). The dipole's western cooling is weak at the surface and also reaches its extreme in the thermocline (50 - 175 meters). This strong cooling expands longitudinally with depth, from an initial range of 120$^\circ$ - 155$^\circ$E at 50 meters to 120$^\circ$ - 170$^\circ$W at 150 meters. Signals are weaker at deeper depths, below 150 meters for the warm eastern region and below 250 meters for the cool western region. 

The second EOF, capturing 9\% of the 3D temperature anomaly variance, represents the NPMM. In its positive phase, EOF 2 shows warm temperature anomalies at the equator around the dateline, with a branch extending northeast toward North America (Fig. \ref{fig:01}(d)). This warming, though weak, extends into the North Pacific, covering a larger area off the North American coast than EOF 1’s North Pacific surface warming. The equatorial subsurface signature of EOF 2 includes warming in the central Pacific in the upper 50 meters, warming in the thermocline, and weak cooling at 120$^\circ$ - 80$^\circ$W from 50 - 150 meters. Elevated warming signals are visible in the center of the basin between 50 - 200 meters, with the maximum warming occurring from 100 - 160 meters at 170$^\circ$ - 120$^\circ$W. This maximum coincides with warm subsurface anomalies of the NPMM related to trade wind charging \cite<TWC;>{Amaya_2019, Anderson_Perez_2015, Anderson_2013}. The wind stress curl from the TWC produces horizontal and vertical circulations in the subsurface, which drive equatorward transport and generate large subsurface temperature anomalies in the central equatorial Pacific.

Our PC 2 incorporates variability associated with the NPMM in that both El Ni\~no and La Ni\~na events project onto negative values in the NPMM time series \cite{Chiang_Vimont_2004}. The exception is the recent 2015-16 El Ni\~no, which appears as a local minima, but its value is slightly positive due to an upward linear trend in PC 2 over the time series ($r$ = 0.48). Despite the NPMM being computed only for the surface, its has a strong correlation with 3D PC 2 of 0.91. 


In both EOFs, the strongest signals occur in the thermocline, indicated by closely-spaced isotherms  (Fig. \ref{fig:02}). In EOF 1, the maximum western signal is deeper than the eastern signal, consistent with the thermocline sloping upward from west to east. Similarly, the maximum signal in EOF 2 occurs at 100 - 160 meters, in the thermocline near the middle of the basin. Due to the strong vertical temperature gradients in these regions, vertical displacement of the thermocline can induce large temperature anomalies. While this mechanism explains EOF 1, thermocline displacement alone does not fully account for the subsurface structure of EOF 2. The central Pacific thermocline warming in EOF 2 likely results from the eastward transport of warm water from the western to the central Pacific, and the equatorward transport of anomalies from the TWC. 

\subsection{E and C indices}
\begin{figure}[h!]
    \centering
    \includegraphics[width=0.8\linewidth]{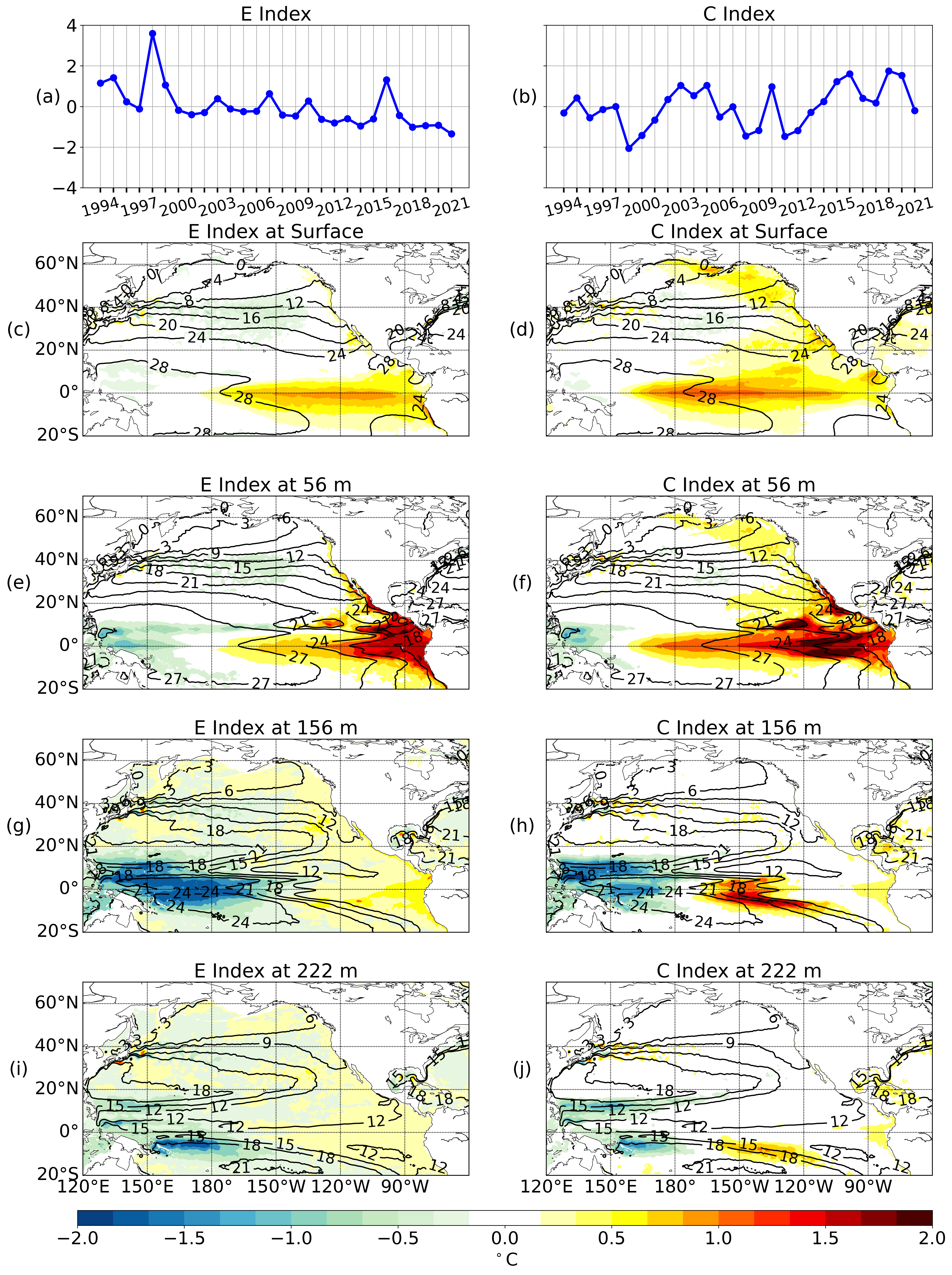}
    \caption{Same as Fig. \ref{fig:01} but for the E and C indices.}
    \label{fig:03}
\end{figure}

Similar to the dipole pattern in EOF 1 (Fig. \ref{fig:01}), the E index pattern exhibits strong warming in the eastern tropical Pacific with negative loadings in the western tropical Pacific (Fig. \ref{fig:03}). However, differences emerge in the locations and behavior of maximum warming starting at the surface. While EOF 1 exhibits a strong warming across the eastern equatorial Pacific, the E pattern is strongest in the east (120$^\circ$ - 90$^\circ$W) and weakens westward. We can also observe this trait in our time series by comparing the E index time series to the same Ni\~no indices as PC 1. The westernmost index (Ni\~no 4) has no significant correlation with E, while the more eastern indices Ni\~no 3 ($r$ = 0.66) and Ni\~no 1+2 ($r$ = 0.75) have higher correlations. Moreover, our E time series is consistent with \citeA{Takahashi2011} in that it captures only strong El Ni\~no events: all La Ni\~na years are nearly 0 (Fig. \ref{fig:03}(a)), and its maxima at 1998 and 2016 correspond to strong El Ni\~no years.

\begin{figure}[h!]
    \centering
    \includegraphics[width=0.7\linewidth]{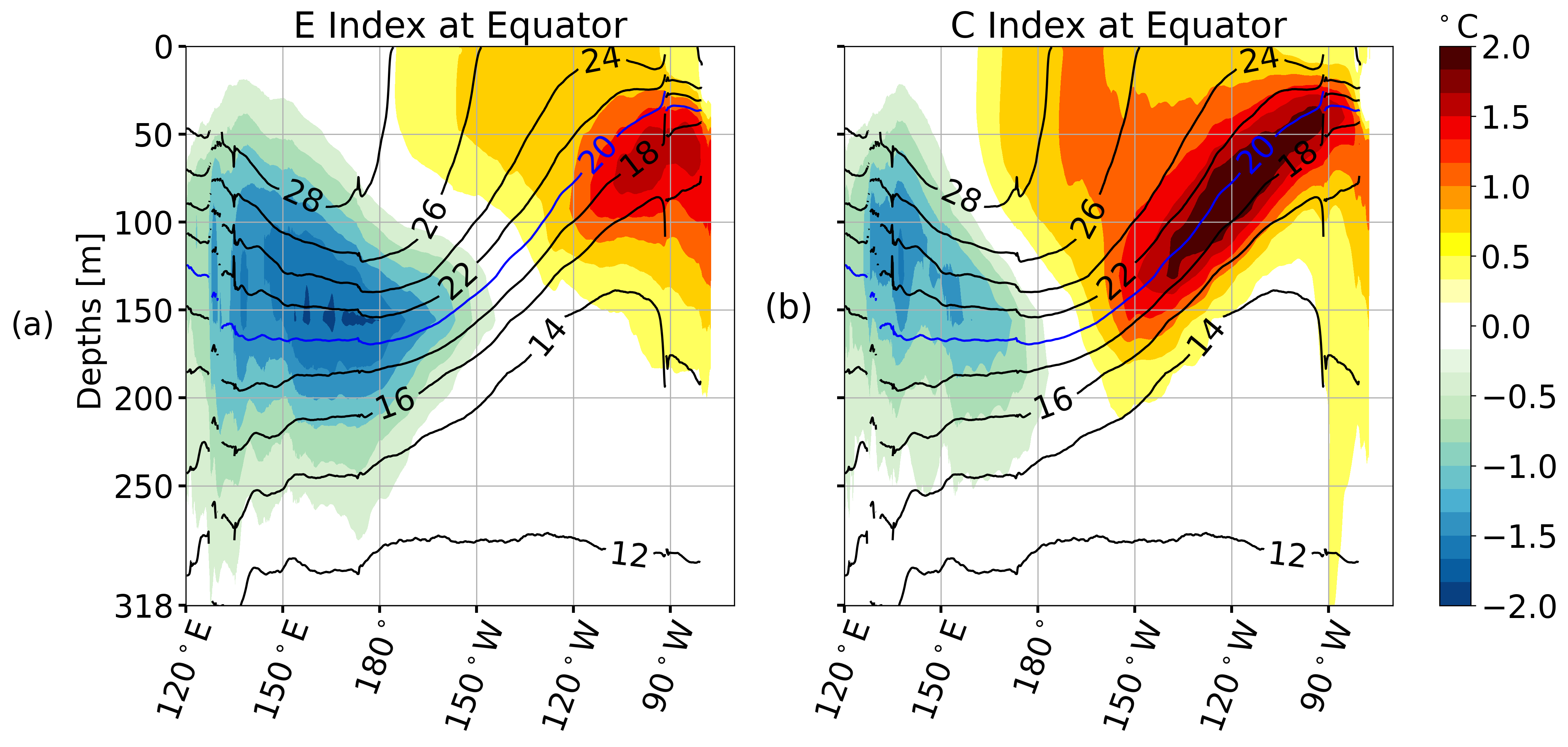}
    \caption{Same as Fig. \ref{fig:02}, but for the E and C indices.}
    \label{fig:04}
\end{figure}

The subsurface of the E pattern (Fig. \ref{fig:04}(a)) has a different vertical structure than the canonical ENSO pattern represented by EOF 1. In the upper 50 meters, the western cooling has a similar weak signal to EOF 1 but extends further east (120$^\circ$ - 170$^\circ$E). Between $\sim$75 - 200 meters, we observe the bulk of the eastern cool anomalies; in these depth layers, cooling reaches as far east as $\sim$160$^\circ$W, covering a larger zonal extent than EOF 1. The warm half of the dipole has a much weaker signal than EOF 1 and is constrained to shallower layers ($\le$200 meters).  Below 200 meters, the eastern Pacific contains no significant signal. The E pattern's eastward emphasis is also reflected in the maximum warming ($\sim$ 40 - 100 meters, $\sim$ 155$^\circ$ - 80$^\circ$W), which never extends past 120$^\circ$W. However, like EOF 1, maximum variability for both halves of the dipole are in the thermocline, with the western maximum lying deeper than the eastern maximum, aligning with the thermocline slope described in the previous section. 

The surface of the C pattern (Fig. \ref{fig:03}(d)) has a strong signal from 160$^\circ$E - 110$^\circ$W in the equatorial Pacific. Its westward-shifted anomalies relative to the E pattern are reflected in its time series correlations with Ni\~no indices, declining from the westernmost index Ni\~no 4 ($r$ = 0.90), followed by the Ni\~no 3 ($r$ = 0.64), while Ni\~no 1 + 2 has no statistically significant relation. Thus, the C surface pattern and time series capture the distinct central Pacific variability expected from CP El Ni\~no. 

For the EMI, both B and D areas are expected to have negative loadings at the surface. Our C pattern's surface expression shows weak to no signal in these areas. The lack of negative loadings could arise from differences to \citeA{Ashok2007} in spatial domains, resolution, time periods, or our 3D versus their 2D calculations. Nevertheless, the C index time series is strongly correlated to the EMI ($r$ = 0.83) and captures the CP El Ni\~no events in its maxima (2005, 2010, 2015, 2019, and 2020).

The C subsurface pattern shows maximum near-surface warming from 180$^\circ$ - 150$^\circ$W (Fig. \ref{fig:04}(b)), consistent with the subsurface CP El Ni\~no expression  \cite{Alexander20112_GapWinds, Yu2009, kao2009, xu2012}. The largest warm anomalies occur east of the dateline in the thermocline from $\sim$150 meters at 150$^\circ$W to $\sim$50 meters at 90$^\circ$W. This thermocline signature likely results from the vertical thermocline displacement in the central-to-eastern equatorial Pacific during CP El Ni\~no’s.


\subsection{Regional Expressions in the California Current System} 
Though our focus thus far has been primarily on the tropical Pacific, the North Pacific contains substantial ENSO-related variability. Both EP and CP El Ni\~no display warming along the coast of North America in their surface pattern expressions (Figs. \ref{fig:03}(c) and (d)), but with vastly different characteristics. These surface expressions exemplify the distinct effects from El Ni\~no diversity on northeast Pacific temperature variability. In this section, we further explore how these leading patterns of variability influence the 3D structure of variability along the U.S West Coast (USWC).

\begin{figure}[h!]
    \centering
    \includegraphics[width=.7\textwidth]{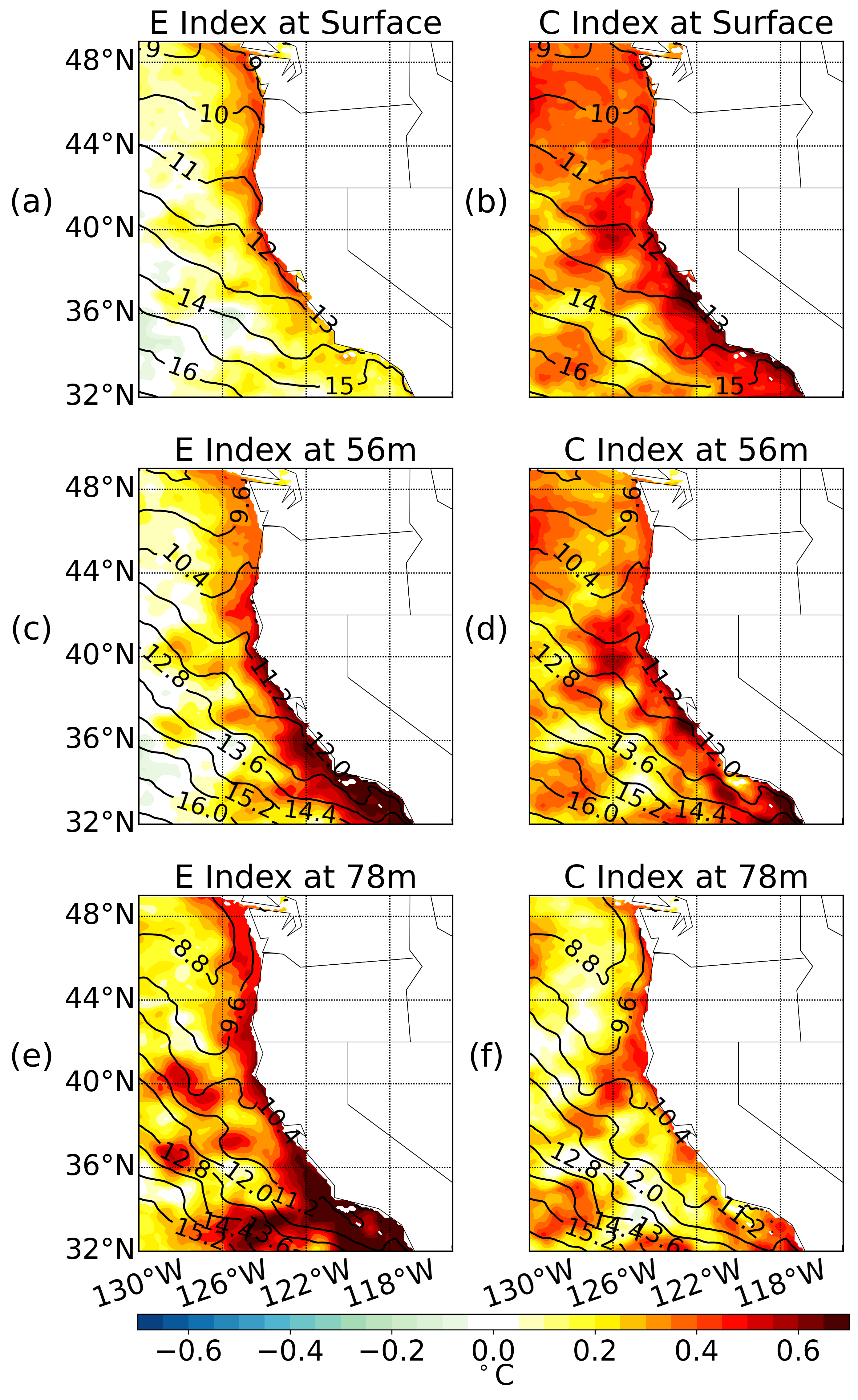}
    \caption{The (left column) E and (right column) C index for the U.S West Coast from surface to 78 meters. Layer depths are irregular as they are taken directly from the gridded GLORYS output. Black contours are isotherms from boreal winter (DJF) climatology.}
    \label{fig:05}
\end{figure}


The California Current System (CCS) is home to a highly productive marine ecosystem that supports a wide range of economically and culturally important human activities. Its sensitivity to ENSO has been widely documented (e.g., \citeA{Frischknecht2015} and \citeA{Jacox_Fiechter_Moore_Edwards_2015}), though the 3D structure of ENSO's influence, as well as the differences between CP and EP patterns, have received relatively little attention. The CCS typically experiences warming during the warm phases of both CP and EP El Ni\~no patterns, though differences in the spatial distribution of their SSTA result in differing dynamics and influence on the CCS \cite{Gregory_2024, Capotondi_2019}. 

\begin{figure}[h!]
    \centering
    \includegraphics[width=0.8\linewidth]{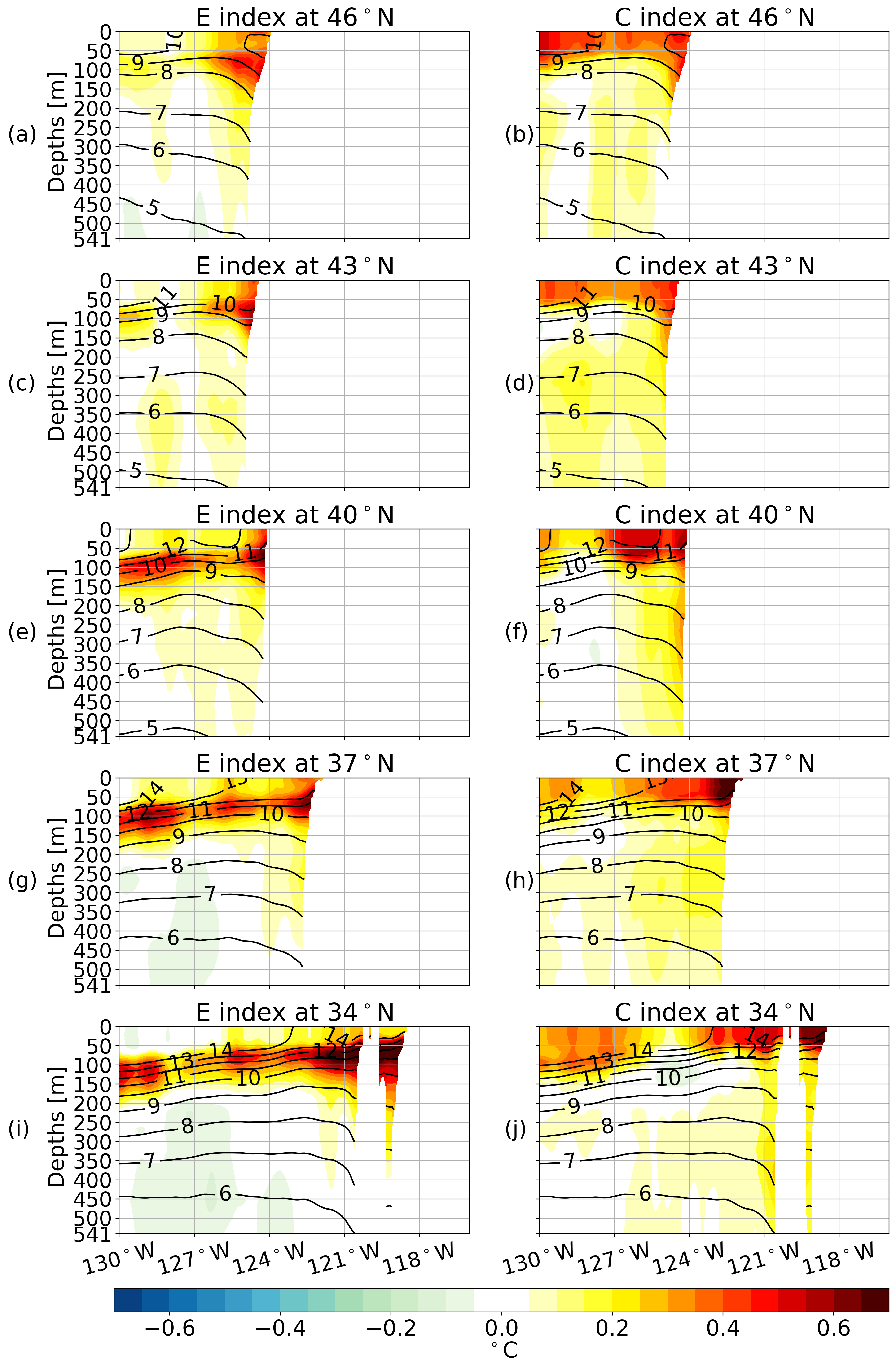}
    \caption{Zonal cross-section cuts of the USWC of the (left column) E and (right column) C index taken from 34$^\circ$N to 46$^\circ$N  in increments of 3$^\circ$ to capture the effects of both El Ni\~no up the coast. Panels were ordered top to bottom from north to south. Black contours are the GLORYS boreal winter climatology.}
    \label{fig:07}
\end{figure}

The 3D warming pattern in the coastal ocean associated with the E index is latitude and depth-dependent. At the surface within a narrow coastal band, warming is strong north of  36$^\circ$N and weaker south of  36$^\circ$N (Fig. \ref{fig:05}(a)). The E subsurface pattern intensifies in the thermocline at depths of $\sim$50 - 100 meters (Fig. \ref{fig:07}), with the strongest anomalies occurring near the coast, similar to the surface pattern. However, in contrast to the surface waters, the subsurface expression strengthens significantly off Southern California (south of Pt. Conception at $\sim$35$^\circ$N), where the vertical temperature gradient is enhanced (i.e., the thermocline is stronger). These southern subsurface waters experience stronger anomalies, extending farther offshore, than northern waters.



The coastally intensified CCS warming signature associated with EP El Ni\~no is consistent with the influence of oceanic Kelvin waves that propagate eastward along the equator, and poleward along the continental margin as coastally trapped waves. During El Ni\~no events, these waves can deepen the thermocline, causing large anomalies at 50 - 100 meters \cite{Frischknecht2015}. The decreasing warming signal in the higher latitudes is also consistent with coastally trapped wave propagation, as these waves weaken with higher latitudes and contribute less to the overall temperature variability \cite{HERMANN2009, Frischknecht2015, Amaya_2022}. 

Compared to the E pattern warming, the C surface pattern (Fig. \ref{fig:05}(b)) contains stronger and more widespread warming with weaker zonal and meridional temperature gradients. In the subsurface, warming in the C pattern decreases quickly with depth \ref{fig:07}, with coastal warming exhibiting its strongest intensity from the surface to 50 meters. The C pattern's maximum warming is shallow with a broad spatial extent, contrasting the E pattern's narrow coastal band of maximum warming that reaches deep layers. This difference indicates the relative dominance of oceanic teleconnections (i.e., Kelvin/coastally trapped waves) during EP El Ni\~no and atmospheric teleconnections during CP El Niño. 

Both patterns also illustrate their impacts on mesoscale variability. West of the coastal warming, the E pattern shows strong signals in the upper 100 meters at $\sim$36$^\circ$N and 40$^\circ$N (Fig. \ref{fig:05}(e)), areas with permanent meanders in the CCS \cite{Centurioni2008_permanentMeanders}. The corresponding area in the C pattern lacks these features, showing weak warming instead (Fig. \ref{fig:05}(f)). This contrast, that persistent mesoscale features are modulated more by EP than CP El Ni\~no, is an interesting avenue for further exploration.

\section{Discussion and Conclusion}\label{Conclusions}
In this study, we quantitatively described the 3D structure of the dominant modes of ocean variability in the Tropical and North Pacific from the surface to 541 meters. We calculated 3D EOFs on the eddy-resolving GLORYS ocean temperatures for boreal winter to capture ENSO and the NPMM in the first two EOFs. Surface patterns align with previous 2D results from \citeA{Takahashi2011} and \citeA{Vimont2014}, while subsurface results showed consistencies with the known dipole structure of ENSO and the trade wind charging mechanism of the NPMM. The 3D PCs are significantly correlated with surface-based Ni\~no and NPMM indices, which support using 3D results to extend 2D methods. 

We rotate our first two 3D PCs and EOFs to define EP El Ni\~no index (E index), showing a spatial pattern favoring the eastern Pacific, and CP El Ni\~no index (C index) exhibiting characteristic central Pacific variability. While the behavior of these indices is qualitatively consistent with prior studies based on lower resolution 2D temperature fields, our use of high-resolution ($1/12^{\circ}$) data allowed for detailed analysis of regional expressions, specifically in the CCS. Our regional analysis reveals significant differences in how EP and CP El Ni\~no affect the CCS. During positive EP events, warming is confined to the coast, reaches its maximum in the thermocline, and is stronger at lower latitudes. In contrast, CP events have a warming signature with a broader spatial extent, which is surface intensified and confined to the upper $\sim$50 meters. 

While our analysis provides valuable insights into high-resolution 3D regional expressions of ENSO, there is ample scope for expansion of this work into other regions and questions. Future work could include detailed analysis of other coastal areas like Central America or Baja California, which have known connections to EP and CP El Ni\~no \cite{Alexander20112_GapWinds, Sun2006, Feng_2014, Capotondi_2019}. An additional focus on extreme events could test suggested relationships between marine heat waves and ENSO diversity \cite{Gregory_2024}. To the extent that long high-resolution climate runs are available, they could be used to increase sample size and the robustness of the analysis, while also comparing modeled response to observations. Finally, the differing regional expressions of ENSO in the coastal CCS have potential implications for marine species, for example, with CP El Ni\~no being more impactful for wide-ranging pelagic species that live in the upper water column, and EP El Ni\~no being more impactful for benthic species that live deeper and closer to shore.

\acknowledgments
This study was partially supported and monitored by the National Oceanic and Atmospheric Administration – Cooperative Science Center for Earth System Sciences and Remote Sensing Technologies (NOAA-CESSRST) under the Cooperative Agreement Grant \#: NA22SEC4810016. Danielle Lafarga thanks the NOAA-CESSRST-II for the full fellowship support. The statements, findings, conclusions, and recommendations are those of the author(s) and do not necessarily reflect the views of NOAA. This research was also financially supported in part by a U.S. National Science Foundation grant (Award No. IIS2324008), a  NOAA grant (Award No. NA24NESX405C0006-T1-01),  and the U.S. NASA Jet Propulsion Lab’s CAP program.

\section*{Open Research}
\subsection*{Availability Statement}
Datasets for this research are available in the in-text data citation reference \citeA{GLORYS} and are accessible at \url{https://data.marine.copernicus.eu/product/GLOBAL_MULTIYEAR_PHY_001_030/description}. The Jupyter Notebooks used to execute the analysis and plot the figures in this paper are hosted by Zenodo and available at \url{https://doi.org/10.5281/zenodo.17451617} and \url{https://doi.org/10.5281/zenodo.18490047}, respectively. 

\section*{Conflict of Interest Disclosure}
The authors declare that they have no known competing financial interests or personal relationships that could have influenced the work reported in this paper.

%
%

\bibliography{references}

%
%
%
%
%

\end{document}